\documentclass[letterpaper]{article}

\usepackage[margin=1in]{geometry}
\usepackage{setspace}
\usepackage{placeins}

\usepackage[T1]{fontenc}
\usepackage{amsmath,amssymb}

\usepackage{graphicx}
\graphicspath{{figures/}}
\usepackage[labelfont=bf,labelsep=period]{caption}

\usepackage{authblk}

\usepackage[
    backend=biber,
    style=chem-acs,
    articletitle=true
]{biblatex}

\usepackage{lineno}

\usepackage[colorlinks = true,
            linkcolor = blue,
            urlcolor  = blue,
            citecolor = blue,
            anchorcolor = blue]{hyperref}

\usepackage{xcolor}

\title{Machine-Learning-Assisted Rapid Raman Mapping for Stacking Evaluation in Trilayer Graphene}

\author[1,2]{Ryuichi Itoh}
\author[1,2]{Yusuke Oshima}
\author[1,2,3]{Shunsuke Yashima}
\author[5]{Kenji Watanabe}
\author[3]{Takashi Taniguchi}
\author[4,1,2,3,6,7]{Tomohiro Otsuka*}

\affil[1]{Research Institute of Electrical Communication, Tohoku University, 2-1-1 Katahira, Aoba-ku, Sendai 980-8577, Japan}
\affil[2]{Department of Electronic Engineering, Graduate School of Engineering, Tohoku University, 6-6 Aramaki Aza Aoba, Aoba-ku, Sendai 980-0845, Japan}
\affil[3]{Research Center for Materials Nanoarchitechtonics (MANA), National Institute for Materials Science (NIMS), 1-2-1 Sengen, Tsukuba 305-0047, Japan}
\affil[4]{International Quantum Materials Center (Q²), WPI Advanced Institute for Materials Research, Tohoku University, 2-1-1 Katahira, Aoba-ku, Sendai 980-8577, Japan}
\affil[5]{Research Center for Electronic and Optical Materials, National Institute for Materials Science, 1-1 Namiki, Tsukuba 305-0044, Japan}
\affil[6]{Center for Science and Innovation in Spintronics, Tohoku University, 2-1-1 Katahira, Aoba-ku, Sendai 980-8577, Japan}
\affil[7]{Center for Emergent Matter Science, RIKEN, 2-1 Hirosawa, Wako, Saitama 351-0198, Japan}
\date{*Email: tomohiro.otsuka@tohoku.ac.jp}

\begin{document}

\maketitle

\begin{abstract}

Rhombohedral (ABC) graphene and its moiré heterostructures offer platforms for correlated and topological phenomena, including spin- and valley-polarized states, superconductivity, and the quantum anomalous Hall effect. Studying these states in hexagonal boron nitride (hBN)-encapsulated graphene devices requires preserving ABC-stacked regions during fabrication. However, fabrication-induced mechanical deformation can alter stacking order, necessitating repeated verification of ABC-stacked regions. Raman mapping enables nondestructive assessment of stacking distributions, but repeated high signal-to-noise ratio (S/N) measurements are time-consuming. Here, we develop a convolutional neural network (CNN) approach to estimate stacking-sensitive Raman 2D-band skewness from short-acquisition, low-S/N spectra. Evaluation using measured high-S/N spectra with added simulated Gaussian noise showed that incorporating neighboring spectra improved estimation accuracy at moderate to high noise levels, whereas further expanding the spatial input provided no consistent benefit.
We validated the approach using independent short-acquisition measurements on bare trilayer graphene and hBN-encapsulated trilayer graphene retained on polypropylene carbonate/polydimethylsiloxane stamps. With approximately tenfold shorter spectral acquisition times per measurement point, a central-spectrum CNN (C1) reduced mean absolute errors (MAEs) relative to direct calculation by 28.9\% and 34.4\% for the two sample types, respectively. Incorporating neighboring spectra using a CNN with a \(3 \times 3\) spatial input patch (C3) further reduced MAEs by 15.5\% and 9.4\% relative to C1. Sensitivity and input-replacement analyses further supported the contributions of selected Raman-shift channels within the 2D band and neighboring spectra to estimation accuracy. Together, these findings demonstrate the feasibility of CNN-assisted skewness estimation from short-acquisition Raman spectra, with C3 achieving mean MAEs close to those between repeated high-S/N measurements at approximately tenfold shorter spectral acquisition times per measurement point. This approach offers a potential route to more efficient verification of ABC-stacked regions during graphene device fabrication.

\end{abstract}

\section*{Keywords}

rhombohedral graphene;
trilayer graphene;
Raman spectroscopy;
stacking order;
2D-band skewness;
machine learning
\section{Introduction}

Rhombohedral (ABC) graphene and its moiré systems have attracted considerable interest as platforms for exploring correlated and topological quantum phenomena, including spin- and valley-polarized states\autocite{zhouHalfQuartermetalsRhombohedral2021,liuSpontaneousBrokensymmetryInsulator2024,hanCorrelatedInsulatorChern2024}, superconductivity\autocite{zhouSuperconductivityRhombohedralTrilayer2021,choiSuperconductivityQuantizedAnomalous2025,kumarSuperconductivityDualsurfaceCarriers2026}, and the quantum anomalous Hall effect\autocite{choiSuperconductivityQuantizedAnomalous2025,luFractionalQuantumAnomalous2024,luExtendedQuantumAnomalous2025,xieTunableFractionalChern2025}, owing to their flat electronic bands and associated strong electron correlations\autocite{koshinoTrigonalWarpingBerrys2009,zhangBandStructure$ABC$stacked2010}. In multilayer graphene, the electronic structure depends not only on the layer number but also on the stacking configuration, with Bernal and rhombohedral stacking giving rise to distinct band structures even at the same layer number\autocite{minChiralDecompositionElectronic2008,baoStackingdependentBandGap2011}.

To probe these electronic states through transport measurements, graphene is incorporated into van der Waals heterostructures with layered materials such as hexagonal boron nitride (hBN). Exfoliated multilayer graphene flakes used for such device fabrication can contain both Bernal- and rhombohedral-stacked regions\autocite{luiImagingStackingOrder2011}. Mechanical strain and shear introduced during fabrication can alter stacking order, potentially converting ABC to Bernal (ABA) stacking\autocite{yangStackingOrderGraphite2019,geisenhofAnisotropicStrainInducedSoliton2019}. Although ABC regions have been physically isolated from neighboring ABA regions to facilitate the fabrication of ABC-stacked devices\autocite{liuSpontaneousBrokensymmetryInsulator2024,chenEvidenceGatetunableMott2019,zhouLayerpolarizedFerromagnetismRhombohedral2024}, such isolation does not guarantee the preservation of ABC stacking during subsequent fabrication\autocite{chenEvidenceGatetunableMott2019}. Therefore, using ABC-stacked regions in devices requires repeated verification of their stacking order throughout fabrication.

Raman spectroscopy provides an effective means of verifying stacking order during fabrication. In few-layer graphene, the Raman 2D-band line shape is sensitive to the stacking configuration, enabling nondestructive mapping of the spatial distribution of Bernal and rhombohedral stacking\autocite{luiImagingStackingOrder2011,congRamanCharacterizationABA2011}. However, acquiring spectra at high spatial sampling density while maintaining a sufficient signal-to-noise ratio (S/N) at each point requires a long acquisition time, particularly when mapping multiple flakes. Repeating such mapping at multiple fabrication stages further increases the total time required for stacking verification (Figure 1a).

\begin{figure}[htbp]
    \centering
    \includegraphics[width=\linewidth]{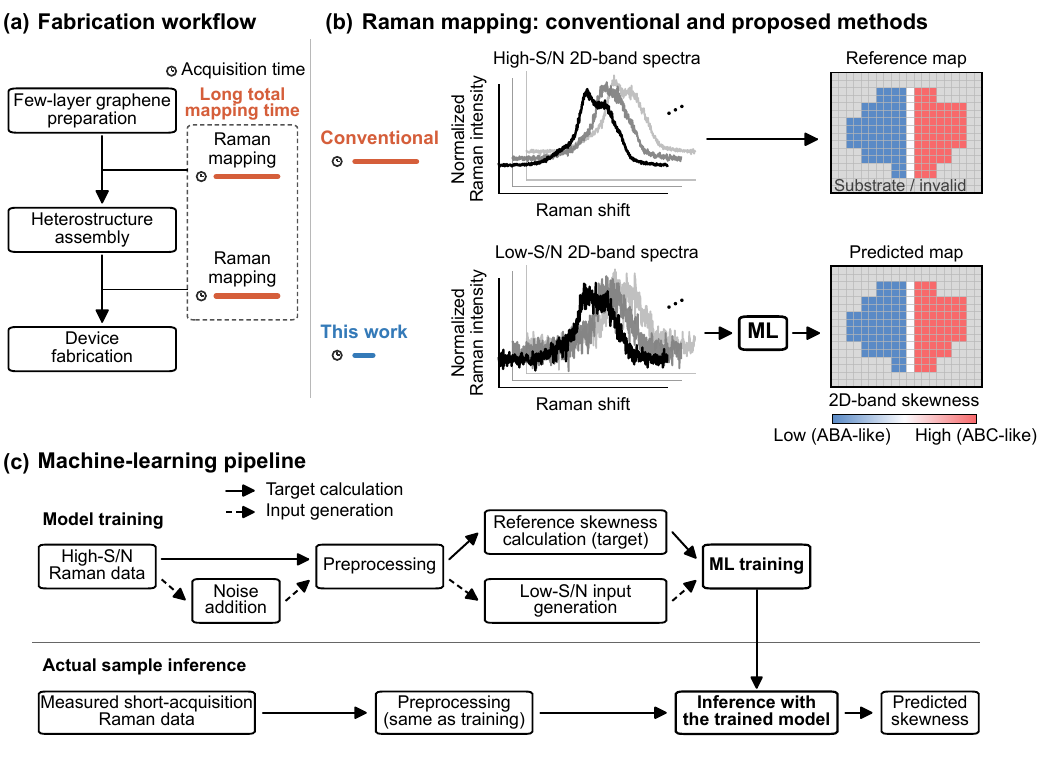}
    \caption{Concept and workflow of CNN-assisted Raman mapping. (a) Schematic fabrication process involving repeated Raman measurements. (b) Comparison of conventional high-S/N mapping and CNN-based skewness estimation from short-acquisition spectra. Raman spectra are measured, whereas skewness maps and acquisition-time indicators are schematic. High and low skewness indicate ABC-like and ABA-like regions, respectively. (c) Training and inference pipeline: high-S/N skewness targets and inputs generated by adding simulated Gaussian noise for training, followed by inference on independently measured short-acquisition spectra.}
    \label{fig:overview}
\end{figure}

Shortening the spectral acquisition time at each measurement point reduces the total time required for Raman mapping, but the associated decrease in S/N may compromise the accuracy of the extracted stacking information. Machine learning (ML) offers one possible strategy for mitigating this trade-off by extracting information from low-S/N Raman data. ML methods, including deep learning, have been applied to Raman spectral denoising and reconstruction\autocite{horganHighThroughputMolecularImaging2021,heNoiseLearningInstruments2024} and to the estimation of structural properties such as the twist angle in bilayer graphene\autocite{solis-fernandezMachineLearningDetermination2022,chenDeepLearningEnabledFastRaman2025}. However, these studies have not directly addressed the recovery of stacking-sensitive Raman information from low-S/N measurements. Furthermore, for stacking-order evaluation, the extent to which spectral acquisition time can be reduced while reproducing the corresponding high-S/N reference spatial distribution remains unclear.

A key design choice is therefore the stacking-sensitive quantity to be predicted from low-S/N Raman measurements. Bernal and rhombohedral stacking produce distinct Raman 2D-band line shapes, and the full width at half maximum (FWHM) has been widely used to identify stacking order\autocite{luiImagingStackingOrder2011,congRamanCharacterizationABA2011}. However, because the 2D-band linewidth can also vary with strain and its spatial inhomogeneity, FWHM may contain contributions from local strain introduced during fabrication\autocite{neumannRamanSpectroscopyProbe2015}. An alternative stacking-sensitive descriptor is Raman 2D-band skewness, which quantifies line-shape asymmetry and has been used to distinguish Bernal- and rhombohedral-stacked regions\autocite{marityEnrichmentRhombohedralStacking2026}. 

Here, we use a convolutional neural network (CNN) to predict the 2D-band skewness corresponding to a high-S/N reference measurement from low-S/N Raman data (Figure 1b). To test the feasibility of this approach in the smallest graphene system that can exhibit both ABA and ABC stacking, we use trilayer graphene (TLG). For model development, we add simulated Gaussian noise to experimentally acquired high-S/N Raman data to systematically generate low-S/N inputs with controlled noise levels while preserving the corresponding high-S/N reference skewness values. Because Raman mapping provides spectra from spatially neighboring measurement points, we compare CNN models with different spatial input ranges to evaluate their performance under simulated low-S/N conditions. Figure 1c illustrates the workflow from model development using simulated Gaussian noise to application in experimental validation.

For experimental validation, we acquire high-S/N reference and short-acquisition Raman maps of bare TLG on SiO\textsubscript{2}/Si substrates and hBN/TLG/hBN stacks retained on polypropylene carbonate (PPC)/polydimethylsiloxane (PDMS) stamps, representing different stages of device fabrication. Evaluating stacking order while the assembled stacks remain on the transfer stamps could facilitate early decisions on whether to proceed with further device fabrication. To separately evaluate learning-based estimation and the additional improvement associated with incorporating neighboring spectra, we first compare direct skewness calculation with a CNN using only the central spectrum (C1), and then compare C1 with a CNN incorporating neighboring spectra. We evaluate how estimation accuracy varies with the acquisition-time reduction factor and how well the predicted maps reproduce the reference spatial distributions. These experimental evaluations assess whether spectral acquisition time per measurement point can be reduced while maintaining mean skewness estimation errors close to those between repeated high-S/N measurements.

\section{Experimental Section}
\subsection{Sample Preparation and Raman Measurements}
Bare TLG and hBN flakes were prepared on SiO\textsubscript{2}/Si substrates by mechanical exfoliation. hBN/TLG/hBN stacks were assembled using a dry-transfer technique with a PPC/PDMS stamp and retained on the stamp\autocite{pizzoccheroHotPickupTechnique2016}. Raman measurements were performed on bare TLG on SiO\textsubscript{2}/Si substrates and hBN/TLG/hBN stacks on PPC/PDMS stamps. Raman spectra of the 2D band were acquired using a HORIBA LabRAM HR-800 Raman microscope with 532 nm excitation, a 100× objective, and an 1800 grooves/mm grating at room temperature under ambient conditions. The laser was operated at the instrument's 100\% power setting without additional attenuation (approximately 2.6 mW, measured after the objective lens).

High-S/N Raman maps acquired from the model-development samples were used for machine-learning model development and validation. For experimental validation, reference maps and multiple short-acquisition Raman maps were acquired from an independent sample set.

\subsection{Raman Preprocessing and Preparation of Reference and Reduced-S/N Data}
The model-development dataset consisted of target skewness values calculated from the reference Raman spectra and reduced-S/N input spectra generated by adding simulated Gaussian noise to those spectra. Prior to preprocessing, Raman spectra containing narrow spike-like artifacts were identified and excluded from the analysis. PDMS-background subtraction was applied to PPC/PDMS-supported stacks but not to bare TLG. Linear baseline subtraction was applied to both sample types. Savitzky–Golay (SG) smoothing with a polynomial order of 3 was then performed using a window size of 11 for high-S/N reference skewness and quality control, and 61 for reduced-S/N spectra used as CNN inputs or for direct skewness calculation. The selection of the smoothing window is described in the Supporting Information, Section S3. To ensure data quality, reference skewness was calculated only from spectra retained after screening based on a 2D-band peak-intensity threshold of 100, an S/N threshold of 10, and an FWHM range of 50--75~\(\mathrm{cm}^{-1}\). The FWHM used for quality screening was obtained from a Lorentzian fit to the smoothed 2D band. Details of the Raman preprocessing and quality control are provided in the Supporting Information, Section S1.

The reference skewness \(S\) was calculated from the contiguous spectral region at or above 70\% of the 2D-band maximum within 2580--2760~\(\mathrm{cm}^{-1}\). Denoting the Raman shift and intensity within this region as \(\omega_i\) and \(I_i\), respectively,

\begin{equation}
\label{eq:skewness}
\begin{aligned}
S &=
\frac{
\sum_i I_i(\omega_i-\bar{\omega})^3/\sum_i I_i
}{
\left[
\sum_i I_i(\omega_i-\bar{\omega})^2/\sum_i I_i
\right]^{3/2}
},\\
\bar{\omega} &=
\frac{\sum_i I_i\omega_i}{\sum_i I_i}.
\end{aligned}
\end{equation}

The reduced-S/N inputs were generated by adding zero-mean Gaussian noise to the raw reference spectra before preprocessing. The standard deviation of the added noise was defined as

\begin{equation}
\label{eq:noise}
\sigma_{\mathrm{noise}} = \alpha A_{\mathrm{pp}},
\end{equation}

where \(A_{\mathrm{pp}}\) is the peak-to-peak signal amplitude of each high-S/N reference spectrum over 2550--2800~\(\mathrm{cm}^{-1}\), calculated using the unnormalized spectrum preprocessed with an SG window size of 11. Here, \(\alpha\) denotes the noise level relative to the
reference signal amplitude and takes values of \(0\), \(0.05\), \(0.10\), \(0.15\), \(0.20\), and \(0.25\).

\subsection{Machine-Learning Model Development and Validation}
To predict reference skewness from reduced-S/N spectra, we compared three CNN regression models with different spatial input ranges. C1 used only the center measurement point with \(1 \times 1\) convolutions, whereas C3 and C5 used \(3 \times 3\) and \(5 \times 5\) local spatial input patches, respectively. Both C3 and C5 used \(3 \times 3\) convolution kernels. To separately evaluate learning-based estimation and the additional improvement associated with incorporating neighboring spectra, we compared direct skewness calculation with C1 and C1 with C3, respectively. C5 was tested to examine whether a larger spatial input range provided further benefit. Raman-shift intensities were treated as input channels, with convolution applied only over the \(x\)--\(y\) spatial dimensions of the map.

Model generalization was evaluated separately for bare TLG and PPC/PDMS-supported stacks using sample-wise leave-one-sample-out (LOSO) validation. The development datasets comprised 97 physical samples of bare TLG and 25 physical samples of PPC/PDMS-supported stacks. In each fold, one entire physical sample was held out for evaluation, and the model was trained using only the remaining data. An additional binary validity-mask channel was used to distinguish valid reduced-S/N spectra from invalid or unavailable positions within each input patch. The thresholds used to determine spectral validity were selected using only the training samples in each LOSO fold to maximize the overlap between reduced-S/N and high-S/N reference validity masks derived from the screening described in Section 2.2. For the stacked samples, the PDMS background was estimated using only the training samples in each fold.

For CNN inputs, each preprocessed spectrum was shifted by its minimum intensity and normalized by its peak-to-peak amplitude. The normalized spectral inputs were then standardized using statistics derived only from the training data. Reference skewness values were separately standardized using the training-data statistics, and predictions were transformed back to the original skewness scale for evaluation.

A weighted mean squared error was used as the loss function to account for differences in the number of measurement points among samples and in the frequency of reference skewness values. Training data were randomly sampled from candidates comprising one noise-free version and ten noise realizations at each nonzero noise level, with approximately balanced numbers of samples across physical samples and noise levels. In each LOSO fold, a single model was trained using data covering these noise levels and evaluated on the held-out sample at each noise level. At nonzero noise levels, the results from ten noise realizations were averaged to obtain the performance metrics for each fold. The regression slope was calculated by linearly regressing predicted skewness against reference skewness.

For experimental validation, separate C1 and C3 models were retrained for each sample type using the full development dataset, excluding the experimental-validation samples. Details of model development and validation are provided in the Supporting Information, Section S2.

\subsection{Measured Short-Acquisition Validation and Performance Evaluation}
Independent of the evaluation with simulated Gaussian noise, C1 and C3 were evaluated using high-S/N reference and short-acquisition Raman maps acquired at corresponding positions for 11 independent samples of each type: bare TLG and PPC/PDMS-supported stacks. The corresponding deployment models were applied to each short-acquisition map without additional training. The paired high-S/N reference and short-acquisition maps used for prediction evaluation were acquired with a spatial step of 1~\(\mu\mathrm{m}\). For each short-acquisition condition, the thresholds for the reduced-S/N validity masks were selected using the other 10 samples to maximize their overlap with high-S/N reference validity masks. The selected thresholds were then applied to the evaluated sample's short-acquisition spectra to construct the CNN input validity masks. The short-acquisition measurement conditions are summarized in Table S1 of the Supporting Information.

For comparison, skewness was calculated directly from the same short-acquisition spectra using the preprocessing and skewness-calculation procedure described in Section 2.2 (Direct calculation). For each method, the mean absolute error (MAE) was calculated for each physical sample as
\begin{equation}
\label{eq:MAE}
\mathrm{MAE} = \frac{1}{N_{\mathrm{eval}}}
\sum_{i=1}^{N_{\mathrm{eval}}}
\left| \hat{S}_i - S_i^{\mathrm{ref}} \right|,
\end{equation}
where $\hat{S}_i$ and $S_i^{\mathrm{ref}}$ are the estimated and high-S/N reference skewness values at the $i$-th evaluation point, respectively, and $N_{\mathrm{eval}}$  is the number of evaluation points within the sample. MAEs for Direct, C1, and C3 were calculated using the same evaluation points, restricted to positions valid in both the high-S/N reference and reduced-S/N maps. The mean and standard deviation (SD) of the MAEs were then calculated across the 11 samples. To establish a high-S/N repeatability MAE as a reference scale for estimation errors, three high-S/N measurements were acquired for each of three physical samples of each sample type, yielding nine pairwise MAEs. Additional details of the validation procedures and high-S/N reference selection are provided in the Supporting Information, Sections S2 and S3, respectively.

The total spectral acquisition time per measurement point, \(T_{\mathrm{acq}}\), was defined as the product of the acquisition time per accumulation, \(t_{\mathrm{acc}}\), and the number of accumulations, \(N_{\mathrm{acc}}\):

\begin{equation}
\label{eq:acquisition_time}
T_{\mathrm{acq}} = t_{\mathrm{acc}}N_{\mathrm{acc}}.
\end{equation}

The spectral acquisition-time reduction factor, \(R_{\mathrm{acq}}\), for a short-acquisition condition relative to the reference condition was calculated as

\begin{equation}
\label{eq:reduction_factor}
R_{\mathrm{acq}} =
\frac{T_{\mathrm{acq,ref}}}
     {T_{\mathrm{acq,reduced}}}.
\end{equation}

Here, ref and reduced denote the reference and short-acquisition conditions, respectively.

\section{Results and Discussion}
\subsection{Evaluation with Simulated Gaussian Noise}
Figure 2 shows the MAE and regression slope as functions of the level of added Gaussian noise for C1, C3, and C5. Both bare TLG and PPC/PDMS-supported stacks were evaluated using sample-wise LOSO validation.

For both sample types, C1, which uses only the central spectrum, yielded the lowest MAE without added noise. At moderate to high noise levels, however, C3 and C5, which incorporate neighboring spectra, achieved lower MAEs than C1. At a noise level of 15\%, the MAE for bare TLG decreased from 0.0095 with C1 to 0.0077 with C3. A similar trend was observed for the PPC/PDMS-supported stacks, consistent with a contribution from neighboring spectra to improved estimation accuracy under low-S/N conditions.

However, expanding the input patch from \(3 \times 3\) to \(5 \times 5\) did not consistently improve performance. For bare TLG at a noise level of 15\%, C5 achieved a slightly lower MAE than C3, whereas the regression slope decreased from 0.78 for C3 to 0.75 for C5. A similar trend was observed for the PPC/PDMS-supported stacks. The favorable performance of C3 under noisy conditions may reflect a trade-off between the benefit of incorporating neighboring spectra and the potential for greater spectral variation as the input patch expands.

\begin{figure}[htbp]
    \centering
    \includegraphics[width=\linewidth]{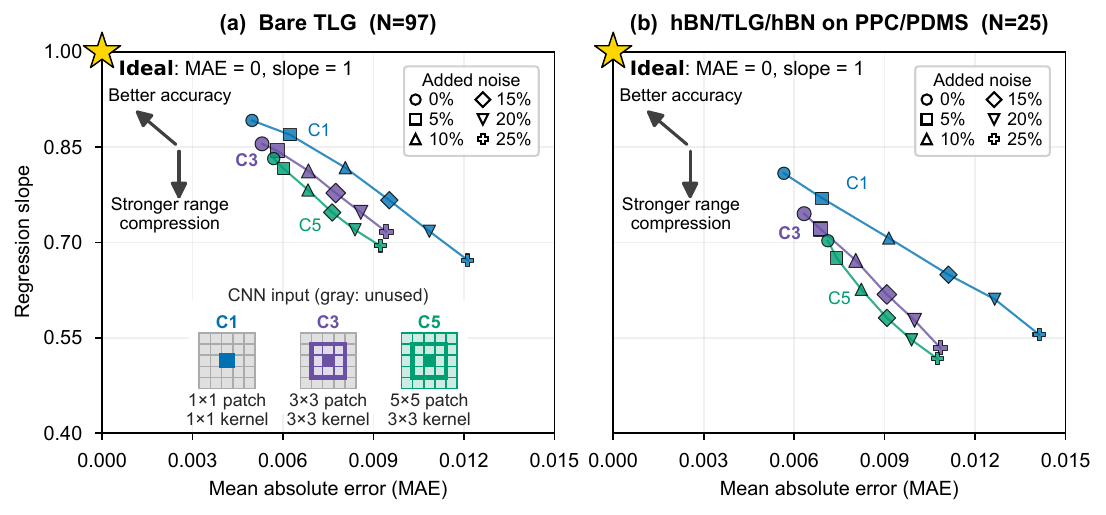}
    \caption{Noise-dependent CNN performance with different spatial input sizes. Sample-wise leave-one-sample-out (LOSO) results for (a) bare TLG (\(N = 97\)) and (b) hBN/TLG/hBN on PPC/PDMS (\(N = 25\)), where \(N\) denotes the number of physical samples. MAE and regression slope are compared among C1, C3, and C5, using \(1 \times 1\), \(3 \times 3\), and \(5 \times 5\) input patches, respectively, at added noise levels of 0--25\% relative to the Raman peak-to-peak amplitude. Schematics illustrate the input patches and convolution kernels.}
    \label{fig:LOSO}
\end{figure}

\FloatBarrier

\subsection{CNN-Based Estimation from Measured Short-Acquisition Spectra}
To evaluate the effect of CNN-based estimation on skewness accuracy, we first compared direct skewness calculation with C1 using measured short-acquisition spectra. For bare TLG on SiO\textsubscript{2}/Si substrates, a measurement condition of \(1.5~\mathrm{s} \times 5\) accumulations was selected as the high-S/N reference based on the acquisition-time dependence of skewness MAE (Figure S2a).

Figure 3a compares representative skewness maps obtained from the high-S/N reference, direct calculation from short-acquisition spectra, and C1 predictions. Direct calculation from short-acquisition spectra produced increased spatial fluctuations in skewness, making the major spatial features of the high-S/N reference map more difficult to identify as \(R_{\mathrm{acq}}\) increased. In contrast, C1 suppressed these fluctuations and more clearly reproduced the locations of high-skewness regions and other major spatial features.

To quantify this improvement, we evaluated MAE as a function of \(R_{\mathrm{acq}}\) across 11 independent physical samples (Figure 3b). As \(R_{\mathrm{acq}}\) increased, the MAE increased substantially for direct calculation, whereas the increase was smaller for C1. At  \(R_{\mathrm{acq}} = 10\) (\(0.25~\mathrm{s} \times 3\) accumulations), the MAE was \(0.0141 \pm 0.0019\) for direct calculation and \(0.0100 \pm 0.0015\) for C1 (mean \(\pm\) SD), corresponding to reductions of 28.9\% in mean MAE and 20.8\% in SD. Under this condition, C1 achieved a lower MAE than direct calculation for all 11 samples.

We then extended the short-acquisition validation to hBN/TLG/hBN stacks retained on PPC/PDMS stamps to assess the applicability of the method during device fabrication. Unlike bare TLG on SiO\textsubscript{2}/Si substrates, where optical interference can enhance Raman intensity\autocite{wangInterferenceEnhancementRaman2008}, these stacks are measured in a different optical environment and their Raman spectra contain additional background signals from PDMS\autocite{yuwangLargeareaContaminationfreeGraphene2013}, making Raman measurements more challenging. A measurement condition of \(10~\mathrm{s} \times 5\) accumulations was selected as the high-S/N reference based on the acquisition-time dependence of skewness MAE (Figure S2b).

Figure 3c compares representative skewness maps obtained from the high-S/N reference, direct calculation from short-acquisition spectra, and C1 predictions. As observed for bare TLG, direct calculation exhibited increased spatial fluctuations in skewness with shorter acquisitions, whereas C1 suppressed these fluctuations and more clearly reproduced the major spatial features.

Figure 3d presents the quantitative evaluation across 11 independent physical samples. At \(R_{\mathrm{acq}} \approx 10\) (\(1.66~\mathrm{s} \times 3\) accumulations), the MAE was \(0.0148 \pm 0.0026\) (mean \(\pm\) SD) for direct calculation and \(0.0097 \pm 0.0018\) for C1, representing reductions of 34.4\% in mean MAE and 30.8\% in SD. Under this condition, C1 also achieved a lower MAE than direct calculation for all 11 samples. However, the reduction in MAE was accompanied by a decrease in the mean regression slope from 0.69 for direct calculation to 0.58 for C1 (Figure S3b). Together, these results demonstrate that CNN-based skewness estimation from low-S/N Raman spectra can reduce estimation errors relative to direct calculation for both sample types, representing different stages of device fabrication.

Further reductions in acquisition time, however, degraded estimation accuracy. At \(R_{\mathrm{acq}} = 75\) for bare TLG and \(R_{\mathrm{acq}} \approx 75.8\) for PPC/PDMS-supported stacks, the mean MAEs of C1 increased to 0.014 and 0.015, respectively, accompanied by decreases in the mean regression slopes to 0.58 and 0.46 (Figure S3). Nevertheless, representative C1 maps retained the approximate locations of high-skewness regions observed in the high-S/N reference maps, suggesting that CNN-based estimation may still provide useful spatial information under these conditions.

\begin{figure}[htbp]
    \centering
    \includegraphics[width=\linewidth]{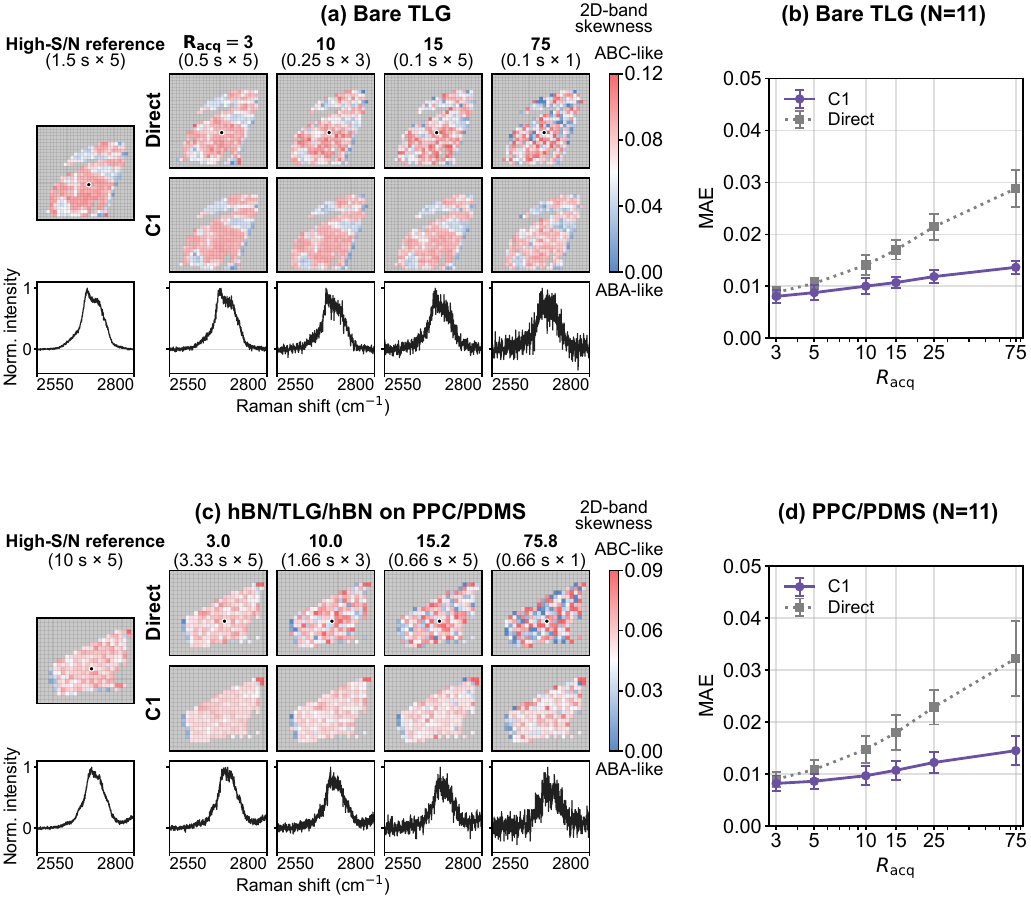}
    \caption{Experimental validation of CNN-assisted Raman skewness estimation. (a, c) High-S/N reference, Direct, and C1-predicted skewness maps for bare TLG and hBN/TLG/hBN on PPC/PDMS, respectively. Black dots indicate the measurement positions corresponding to the Raman spectra shown below the maps. These spectra are raw measurements, with intensity normalization applied only for visualization. (b, d) MAE versus acquisition-time reduction factor \(R_{\mathrm{acq}}\) (\(N = 11\) each). Purple solid lines and circles indicate C1, whereas gray dotted lines and squares indicate Direct (mean \(\pm\) SD across 11 physical samples).}
    \label{fig:measured_validation}
\end{figure}

\FloatBarrier

\subsection{Contribution of Neighboring Spectra to Estimation Accuracy}
To evaluate the additional benefit of using a CNN that incorporates neighboring spectra, we next compared C1 and C3 using the same measured short-acquisition spectra. Figure 4a compares representative skewness maps obtained from the high-S/N reference, C1, and C3 predictions for bare TLG. Both models reproduced the major spatial features of the reference map, with C3 showing fewer local fluctuations at larger \(R_{\mathrm{acq}}\). C3 also achieved lower mean MAEs at all six acquisition conditions (Figure 4c). At \(R_{\mathrm{acq}} = 10\) (\(0.25~\mathrm{s} \times 3\) accumulations), the MAE decreased from \(0.0100 \pm 0.0015\) for C1 to \(0.0085 \pm 0.0012\) for C3 (mean ± SD), corresponding to reductions of 15.5\% in mean MAE and 17.9\% in SD. C3 achieved a lower MAE for all 11 samples at this condition.

Similar results were obtained for PPC/PDMS-supported stacks (Figure 4b,d). At \(R_{\mathrm{acq}} \approx 10\), C3 reduced the mean MAE by 9.4\% (from \(0.0097 \pm 0.0018\) to \(0.0088 \pm 0.0014\)), with a 24.4\% reduction in SD and lower MAE in 9 of the 11 samples.

Because C3 achieved lower mean MAEs than C1 for both sample types, we compared its estimation errors with those between separately acquired high-S/N repeat Raman maps. The mean repeatability MAEs were 0.0074 for bare TLG and 0.0073 for PPC/PDMS-supported stacks. At \(R_{\mathrm{acq}} \approx 10\), the mean MAEs of C3 were 1.15 and 1.21 times the respective mean repeatability MAEs. These results show that the mean MAEs of C3 are close in magnitude to the respective mean high-S/N repeatability MAEs for both sample types, even with an approximately tenfold reduction in spectral acquisition time.

Further reductions in acquisition time, however, degraded quantitative accuracy. At \(R_{\mathrm{acq}}=75\) for bare TLG and \(R_{\mathrm{acq}}\approx75.8\) for PPC/PDMS-supported stacks, the mean MAEs of C3 increased to 0.011 and 0.010, respectively, with mean regression slopes of 0.65 and 0.43 (Figure 4c,d). Nevertheless, representative C3 maps retained the approximate locations of high-skewness regions, suggesting potential utility for preliminary screening before more detailed measurements.

Overall, the measured C1–C3 comparisons demonstrate the additional reduction in mean MAE achieved with the neighboring-spectrum CNN, although improvements in regression slope are not consistent. The performance observed at approximately tenfold shorter acquisition times supports the potential for more efficient stacking evaluation at different stages of device fabrication.

\begin{figure}[htbp]
    \centering
    \includegraphics[width=\linewidth]{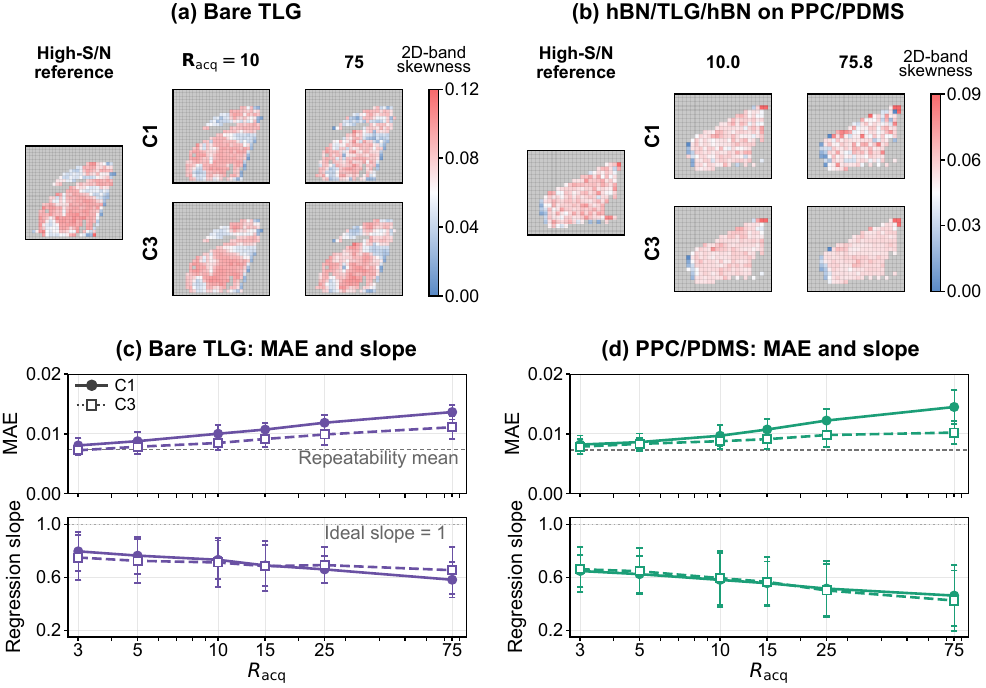}
    \caption{Effect of incorporating neighboring spectra on CNN-based Raman skewness estimation. (a, b) High-S/N reference and C1- and C3-predicted skewness maps for (a) bare TLG and (b) hBN/TLG/hBN on PPC/PDMS at approximately tenfold and 75-fold reductions in spectral acquisition time per measurement point. (c, d) MAE (upper) and regression slope (lower) versus acquisition-time reduction factor \(R_{\mathrm{acq}}\) for (c) bare TLG and (d) PPC/PDMS-supported stacks (\(N = 11\) each). Solid lines with filled circles and dashed lines with open squares indicate C1 and C3, respectively (mean \(\pm\) SD across physical samples). Horizontal gray lines indicate the mean high-S/N repeatability MAE (upper) and ideal regression slope of 1 (lower).}
    \label{fig:C1_vs_C3}
\end{figure}

\FloatBarrier

\subsection{Spectral and Spatial Information Used by the CNN}
To investigate the information used by the CNN, we performed spectral and spatial sensitivity analyses and input-replacement experiments using measured data from bare TLG at \(R_{\mathrm{acq}} \approx 10\), while keeping the trained C3 model fixed (Figure 5).  Sensitivity was defined as the absolute gradient of predicted skewness with respect to standardized CNN input intensities:\autocite{simonyanDeepConvolutionalNetworks2014}
\begin{equation}
\label{eq:sensitivity}
S(i,\tilde{\nu})
=
\left\langle
\left|
\frac{\partial \hat{s}}{\partial x_i(\tilde{\nu})}
\right|
\right\rangle,
\end{equation}
where $\hat{s}$ is the CNN-predicted skewness, $x_i(\tilde{\nu})$ is the standardized input intensity at Raman shift $\tilde{\nu}$ and position $i$ within the $3 \times 3$ input patch, and $\langle\cdot\rangle$ denotes averaging over evaluation points within each physical sample and then across the 11 samples. In the replacement experiments, selected input components were replaced with values from measured spectra at locations outside the 3 × 3 input patch, and the resulting change in MAE (\(\Delta\mathrm{MAE} = \mathrm{MAE}_{\mathrm{replaced}} - \mathrm{MAE}_{\mathrm{original}}\))  was evaluated.

Spectral sensitivity was nonuniform across the Raman 2D band and concentrated in specific Raman-shift channels (Figures 5a and 5b). The high-sensitivity channels were concentrated near the 2D-band peak, where the mean spectra of the low- and high-skewness groups showed differences in line shape. This correspondence suggests that the CNN uses spectral information associated with 2D-band asymmetry.
 To assess their contribution to estimation accuracy, we selected the 50 highest- and 50 lowest-sensitivity channels for each evaluation sample based on sensitivity analyses of the other 10 physical samples. The selected channels were replaced at all valid positions within the \(3 \times 3\) input patch. Replacing the 50 high-sensitivity channels increased the MAE by 0.0059, whereas replacing the 50 low-sensitivity channels produced a negligible change. The MAE increase caused by replacing high-sensitivity channels exceeded that caused by replacing low-sensitivity channels for all 11 samples. These results indicate that information from high-sensitivity Raman-shift channels contributes more strongly to CNN-based skewness estimation accuracy than information from low-sensitivity channels.

The spatial sensitivity analysis (Figure 5c) showed that the central position of the \(3 \times 3\) input patch exhibited the highest sensitivity among the nine positions, accounting for 32.7\% of the total absolute sensitivity. Nevertheless, sensitivity was also distributed across the eight neighboring positions. Replacing the spectra at these eight positions increased the MAE by 0.0018, with an increase observed for all 11 samples. These findings indicate that although the central spectrum exhibits the highest local sensitivity, neighboring spectra also contribute to skewness estimation accuracy.

Similar analyses were performed for the PPC/PDMS-supported stacks (Figure S4). Replacing the 50 high-sensitivity channels increased the MAE by 0.0040, whereas replacing the eight neighboring spectra increased it by 0.0011, supporting both selective spectral information use and the contribution of neighboring spectra. 

Together, these results indicate that C3 predictions depend on selected Raman 2D-band spectral features and neighboring spectra, consistent with the improved estimation accuracy observed in the measured C1--C3 comparison (Figure 4).

\begin{figure}[htbp]
    \centering
    \includegraphics[width=\linewidth]{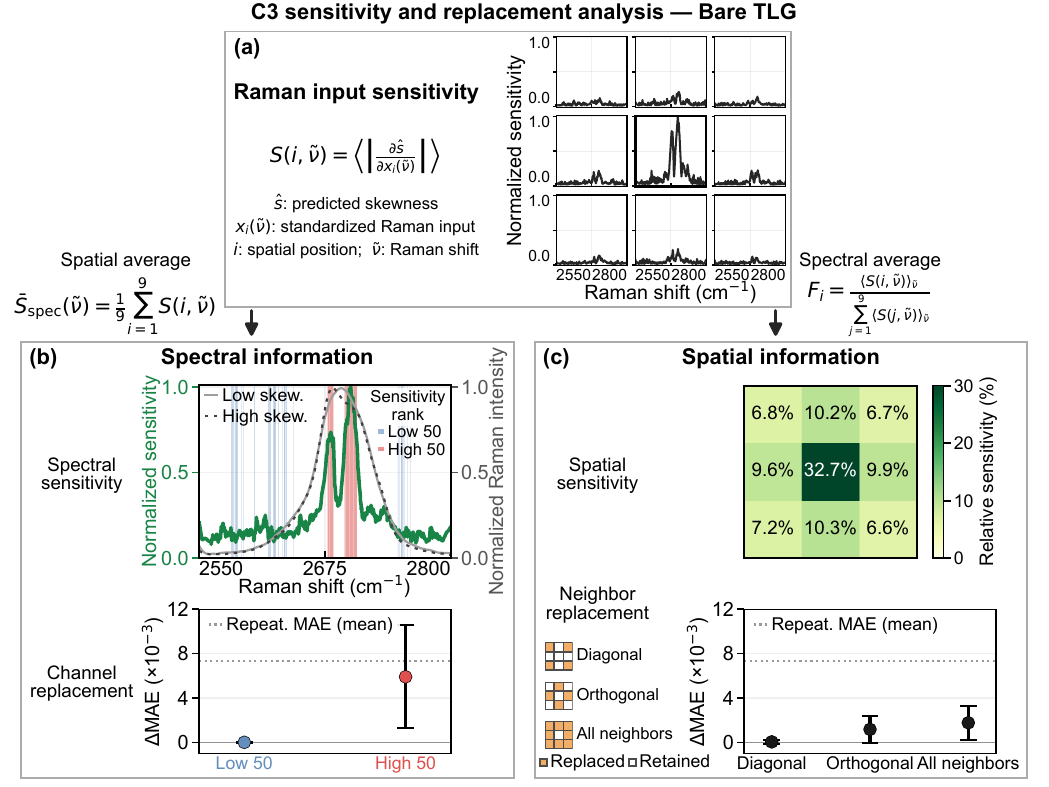}
    \caption{C3 sensitivity and input-replacement analysis for bare TLG. (a) Input sensitivity as a function of Raman shift for each of the nine positions in the \(3 \times 3\) patch. (b) Spatially averaged spectral sensitivity, mean Raman spectra for low- and high-skewness groups, and \(\Delta\mathrm{MAE}\) after replacing sensitivity-ranked spectral channels. (c) Relative spatial sensitivity and \(\Delta\mathrm{MAE}\) after replacing neighboring spectra while retaining the center. Error bars indicate SD across 11 physical samples. Gray dotted lines indicate mean high-S/N repeatability MAE as a reference scale.}
    \label{fig:interpretability}
\end{figure}

\FloatBarrier

\section{Conclusions}
In this study, we experimentally demonstrated CNN-assisted estimation of Raman 2D-band skewness from short-acquisition spectra in trilayer graphene. Sample-wise LOSO validation using simulated Gaussian noise showed that incorporating neighboring spectra improved estimation accuracy under low-S/N conditions, whereas expanding the spatial input range did not consistently improve performance. Among the models tested, C3 with a \(3 \times 3\) spatial input patch provided a favorable balance between MAE and regression slope at moderate to high noise levels.

Experimental validation showed that CNN-based skewness estimation reduced mean MAE relative to direct calculation. At approximately tenfold shorter spectral acquisition times per measurement point, C1 reduced the mean MAE relative to direct calculation by 28.9\% for bare TLG and 34.4\% for hBN/TLG/hBN stacks on PPC/PDMS stamps, the latter representing an intermediate stage of device fabrication. C3 further reduced the mean MAE relative to C1 by 15.5\% and 9.4\%, respectively, with mean MAEs of 1.15 and 1.21 times the respective mean high-S/N repeatability MAEs. Across-sample SDs were also lower for C3 than for C1, and representative prediction maps reproduced the major spatial features of the reference maps. At larger acquisition-time reduction factors, quantitative accuracy deteriorated, although representative maps retained broad spatial features, suggesting potential utility for preliminary screening of candidate regions.

Sensitivity and input-replacement analyses using measured data further supported the contributions of selected Raman-shift channels within the 2D band and neighboring spectra to skewness estimation accuracy. These results provide complementary evidence that C3 utilizes both spectral shape information and local spatial context in its predictions.

The shorter spectral acquisition time per point demonstrated here could reduce the total time required for repeated Raman mapping, facilitating more efficient stacking-order evaluation of multiple graphene flakes throughout device fabrication.

\section*{Associated Content}
\subsection*{Data Availability Statement}
The data supporting the findings of this study are available from the corresponding author upon reasonable request.

\subsection*{Supporting Information}
High-S/N reference selection, Raman preprocessing and quality control, smoothing-window selection, CNN implementation and training procedures, short-acquisition measurement conditions, supplementary validation results, and sensitivity and input-replacement analyses (PDF).

\section*{Acknowledgments}
The authors thank Dr. Michael R. Zielewski for fruitful discussions and constructive feedback on the manuscript.
The authors thank the Laboratory for Nanoelectronics and Spintronics for technical support. Part of this work is supported by Grants-in-Aid for Scientific Research (25H01504), JST FOREST (JPMJFR246L), JST CREST (JPMJCR23A2), JST-ASPIRE (JPMJAP2512), The Foundation for Technology Promotion of Electronic Circuit Board, Mitsubishi Foundation Research Grant, and The Kazuchika Okura Memorial Foundation Research Grant.
K.W. and T.T. acknowledge support from the CREST (JPMJCR24A5), JST and World Premier International Research Center Initiative (WPI), MEXT, Japan.
The authors used ChatGPT (OpenAI) to assist with English translation and language editing of the manuscript, as well as with the development and improvement of Python code used in this study. The authors reviewed and tested the AI-assisted code, performed the analyses using experimental data, and take full responsibility for the reported results and final manuscript content.

\section*{Notes}
The authors declare no competing financial interest.

\printbibliography

\clearpage

\end{document}